\documentclass[
aps, physrev, preprint, unsortedaddress, amsmath,amssymb
]{revtex4-2}

\usepackage{graphicx}% figure files
\usepackage{siunitx}% \qty, \SI
\usepackage{braket}% \ket
\usepackage{xcolor}% \textcolor (revision marking)

\begin{document}

\title{Exceptional-Point-Enhanced Rydberg Atomic Electrometer in a Microwave Cavity}

\author{Xinbing Chen}
\affiliation{School of Integrated Circuits, Beijing University of Posts and Telecommunications, Beijing 100876, China\\
	Beijing Key Laboratory of Brain-inspired Intelligent Computing Chips and Systems, School of Integrated Circuits, Beijing University of Posts and Telecommunications, Beijing 100876, China}

\author{Yipeng Xie}
\affiliation{Key Laboratory of Space Utilization, Technology and Engineering Center for Space Utilization, Chinese Academy of Sciences, Beijing 100094, China\\
	University of Chinese Academy of Sciences, Beijing 100049, China}

\author{Mingwei Lei}
\affiliation{Key Laboratory of Space Utilization, Technology and Engineering
	Center for Space Utilization, Chinese Academy of Sciences,
	Beijing 100094, China}

\author{Cong Cao}
\affiliation{School of Electronic Engineering, Beijing University of Posts and Telecommunications
	, Beijing 100876, China}

\author{Meng Shi}
\email{Corresponding author: shimeng@csu.ac.cn}
\affiliation{Key Laboratory of Space Utilization, Technology and Engineering
	Center for Space Utilization, Chinese Academy of Sciences,
	Beijing 100094, China}

\date{\today}

\begin{abstract}
Rydberg atoms are a promising platform for highly sensitive microwave electrometers owing to their giant dipole moments and self-calibrating capability, but free-space implementations are ultimately limited by the linear-response bound. Non-Hermitian exceptional points (EPs) can overcome this linear-scaling limit, yet their realization in free-space Rydberg systems is hampered by limited tunability and high threshold fields. Here we demonstrate a Rydberg microwave electrometer operating near an EP controlled by a microwave cavity. Placing the Rydberg ensemble inside a microwave cavity resonant with the $|3\rangle\leftrightarrow|4\rangle$ transition modifies the local electromagnetic density of states and reshapes the environment-induced transition rates between the Rydberg states, introducing a controllable dissipation difference $\Delta\gamma$ into the effective Hamiltonian. This shifts the EP from the free-space value $\gamma_c/2$ to $\left|\gamma_c-\Delta\gamma\right|/2$ and provides additional tuning degrees of freedom absent in free space. Near the EP, the spectral splitting scales as the square root of the signal-field amplitude, enhancing the sensitivity to weak electric fields. Because the cavity simultaneously enhances the microwave field and shifts the EP toward lower field strengths, the system can detect weak microwave electric fields at substantially reduced driving powers. The optimized cavity system achieves a sensitivity of $17.49~\mathrm{nV/cm/\sqrt{Hz}}$. Our work establishes a tunable cavity-based platform for non-Hermitian quantum metrology.
\end{abstract}

%% APS authors do not need to supply keywords; uncomment if needed.
%% \keywords{Rydberg, Linear Faraday effect, Atomic sensor}

\maketitle

\section{Introduction}
Rydberg atoms possess transition dipole moments several orders of magnitude larger than those of ordinary atomic transitions~\cite{gallagher1994rydberg,saffman2010quantum,adams2020rydberg}, endowing them with extremely high intrinsic sensitivity to external microwave electric fields~\cite{schlossberger2024rydberg,somaweera2025rydberg,zhang2024rydberg,qinxia2025recent}. In Rydberg microwave electrometry, the field strength is read out from the Autler--Townes splitting of an electromagnetically induced transparency (EIT) spectrum, enabling self-calibrated, SI-traceable measurements with broadband capability~\cite{sedlacek2012microwave,holloway2014broadband,holloway2014broadbandRydberg,liao2020microwave,lei63electric,kasza2025atomic}. This makes Rydberg electrometers a promising platform for applications ranging from microwave metrology to RF communication receivers. Over the past decade, techniques such as heterodyne detection and many-body enhancement have substantially improved their sensitivity and bandwidth~\cite{jing2020atomic,tu2024approaching,yao2026ultra,wang2025high,wang2026machine,wang2026quantum,juhigh}. However, conventional free-space vapor cells suffer from limited interaction volume and lack of field enhancement, resulting in low atom--field coupling efficiency. As a result, conventional linear-response schemes are approaching their fundamental sensitivity limit~\cite{maurya2025optimizing}.

Two main strategies have been pursued to break this limit. One enhances light--matter interactions, for example via the optical cavity Purcell effect, to boost the response amplitude~\cite{wang2023cavity}. Yet such approaches still operate in the linear-response regime and cannot fundamentally surpass the linear scaling limit. The other leverages exceptional points (EPs) in non-Hermitian physics~\cite{miri2019exceptional,ozdemir2019parity}, where the eigenvalue splitting scales as the square root of the perturbation strength, giving a strongly enhanced response to weak fields~\cite{wu2025recent,ye2026micro,wang2026exceptional,niu2025enhancing}. EP-enhanced sensing has recently been demonstrated in free-space Rydberg vapor cells~\cite{liang2026exceptional}, but the EP position can only be tuned via the coupling laser power, and the required threshold field strength is relatively high, hindering effective operation in the weak-field regime.

A microwave cavity offers a different route. Unlike conventional treatments that regard the cavity only as a field-enhancement element~\cite{sandidge2024tunable,xie2026sensitivity}, the cavity in our system also modifies the local electromagnetic density of states and reshapes the environment-induced transition rates between the Rydberg states, introducing a controllable dissipation difference $\Delta\gamma$. This provides an extra control dimension independent of the optical parameters~\cite{liu2025cavity,walker2020cavity,brown2026interfacing}, allowing the EP to be tuned toward lower field strengths while preserving the nonlinear enhancement for weak signals.

In this work, we experimentally demonstrate this concept using a four-level Rydberg system coupled to a microwave cavity resonant with the $|3\rangle\leftrightarrow|4\rangle$ transition. The EP is shifted from $\gamma_{\mathrm{c}}/2$ in free space to $\left|\gamma_{\mathrm{c}}-\Delta\gamma\right|/2$ and can be flexibly tuned through the cavity environment. Near the EP, the system exhibits a square-root-enhanced response to signal fields, enabling highly efficient transduction for weak microwave detection. This work shows that a microwave cavity can act as an active element for non-Hermitian physics in Rydberg systems, where the same cavity enhances the local field and reshapes the environment-induced dissipation. This dual role offers a practical way to optimize the working point of EP-based sensors at low driving power. The remainder of this paper is organized as follows. We first present the theoretical model and experimental setup, then experimentally demonstrate the shifted EP and the nonlinear splitting, subsequently investigate the active tunability of the EP, and finally characterize the electric field sensing performance of the system.

\begin{figure}[t]
	\raggedleft
	\includegraphics[width=\textwidth]{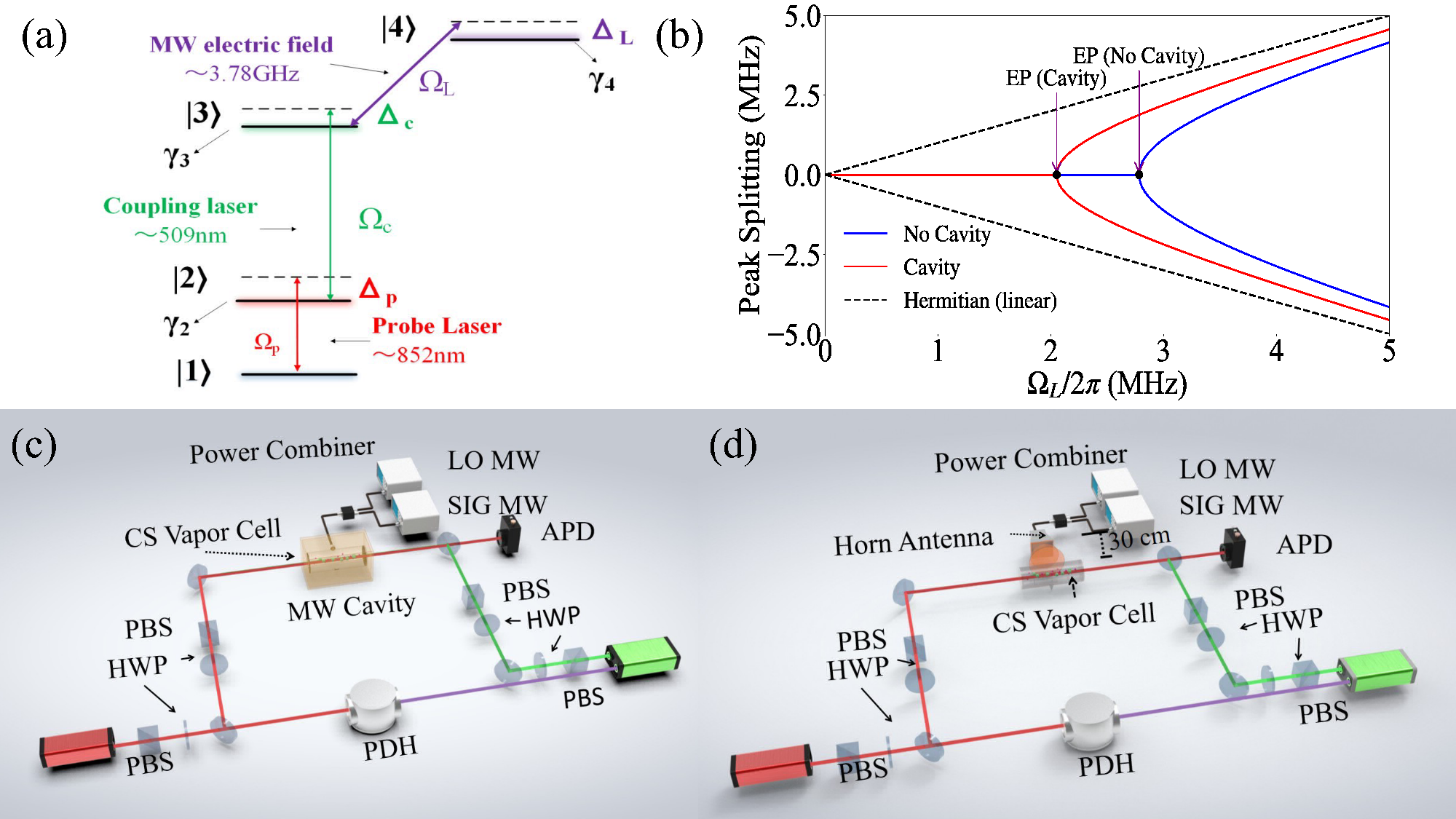}
	\caption{\label{fig:1} Physical model and experimental setup. (a) Four-level Rydberg atomic scheme for cesium. (b) Peak splitting as a function of $\Omega_L$ for three cases: the non-Hermitian system with cavity, the non-Hermitian system without cavity, and the Hermitian system (black dashed line). (c) Schematic of the system with cavity, where the cesium vapor cell is placed inside a microwave cavity. (d) Schematic of the conventional free-space system, where the microwave field is radiated by a horn antenna. }
\end{figure}

\section{Theoretical Model and Method}

As shown in Fig.~\ref{fig:1}(a), we consider a four-level Rydberg system driven by an 852 nm probe laser and a 509 nm coupling laser. State $|1\rangle$ is the ground state, $|2\rangle$ is a low-lying excited state with spontaneous decay rate $\gamma_2$, and $|3\rangle$ and $|4\rangle$ are Rydberg states with natural decay rates $\gamma_3$ and $\gamma_4$, respectively. The probe and coupling fields drive the $|1\rangle \leftrightarrow |2\rangle$ and $|2\rangle \leftrightarrow |3\rangle$ transitions with Rabi frequencies $\Omega_p$ and $\Omega_c$, respectively, while a 3.78 GHz microwave field couples $|3\rangle$ and $|4\rangle$ with Rabi frequency $\Omega_L$. Distinct from conventional free-space configurations, we introduce a microwave cavity resonant with the $|3\rangle \leftrightarrow |4\rangle$ transition. In the rotating frame, the total Hamiltonian of the system (setting \(\hbar=1\)) is written as \(H_0 = -\Delta_p |2\rangle\langle 2| - (\Delta_p + \Delta_c) |3\rangle\langle 3| - (\Delta_p + \Delta_c + \Delta_L) |4\rangle\langle 4| + \frac{\Omega_p}{2} \bigl( |2\rangle\langle 1| + |1\rangle\langle 2| \bigr) + \frac{\Omega_c}{2} \bigl( |3\rangle\langle 2| + |2\rangle\langle 3| \bigr) + \frac{\Omega_L}{2} \bigl( |4\rangle\langle 3| + |3\rangle\langle 4| \bigr)\).In addition to the coherent evolution governed by $H_0$, the atomic system is coupled to its environment (laser fields, vacuum modes, and the microwave cavity), leading to dissipation. The dynamics of the system are described by the Lindblad master equation:
\begin{equation}\label{eq_1}
	\dot{\rho}=-\frac{i}{\hbar}[H_0,\rho]+\mathcal{L}_{\text{pop}}(\rho)+\mathcal{L}_{\text{env}}(\rho)
\end{equation}
where $\mathcal{L}_{\text{pop}}$ and $\mathcal{L}_{\text{env}}$ are the superoperators for population decay and environment-induced transitions, respectively. $\mathcal{L}_{\text{pop}}$ describes the spontaneous emission of the intermediate state $|2\rangle$ and the Rydberg states $|3\rangle,|4\rangle$, with corresponding population decay rates $\gamma_2$, $\gamma_3$, and $\gamma_4$. $\mathcal{L}_{\text{env}}$ characterizes the environment-induced transitions caused by the microwave cavity. The cavity is resonant with the $|3\rangle\leftrightarrow|4\rangle$ transition, modifies the local electromagnetic density of states, and induces bidirectional transitions between the Rydberg states\cite{goy1983observation,cooke1980effects,archimi2022measurements,dung2002resonant}, given by $\mathcal{L}_{\text{env}}(\rho) = \Gamma_{43}\left(L_{43}\rho L_{43}^\dagger - \frac{1}{2}\{L_{43}^\dagger L_{43},\rho\}\right) + \Gamma_{34}\left(L_{34}\rho L_{34}^\dagger - \frac{1}{2}\{L_{34}^\dagger L_{34},\rho\}\right)$ with $L_{43}=|3\rangle\langle 4|$ and $L_{34}=|4\rangle\langle 3|$. By adiabatically eliminating the intermediate state $|2\rangle$ in the fast-decay limit, the system is described by the effective non-Hermitian Hamiltonian\cite{bender1998real}:
\begin{equation}\label{eq:H_eff}
	H_{\rm eff} = \frac{1}{2}
	\begin{pmatrix}
		- i \gamma_p & -i \Omega_{\rm eff} & 0  \\
		-i \Omega_{\rm eff} & - i \gamma_c -i \Gamma_{3} & \Omega_L \\
		0 & \Omega_L  & -i \Gamma_{4}
	\end{pmatrix},
\end{equation}
where $\Gamma_2/2 = \gamma_2/2$, $\Gamma_3/2 = \Gamma_{34}/2 + \gamma_3/2$, and $\Gamma_4/2 = \Gamma_{43}/2 + \gamma_4/2$ are the total effective coherence decay rates of states $|2\rangle$, $|3\rangle$, and $|4\rangle$. Here, $\Gamma_{43}$ and $\Gamma_{34}$ are the bidirectional transition rates between the Rydberg states jointly induced by the thermal environment and the microwave cavity. Specifically, the downward rate $\Gamma_{43}$ stems from the cavity-enhanced spontaneous emission (Purcell effect) and the thermal-photon-induced stimulated emission, while the upward rate $\Gamma_{34}$ arises from the absorption of thermal photons. Since the cavity boundary modifies the local electromagnetic density of states, both transition rates are modulated by the cavity. In thermal equilibrium, they are given by $\Gamma_{43} = (\bar{n} + 1)\Gamma_{\text{vac}}$ and $\Gamma_{34} = \bar{n}\Gamma_{\text{vac}}$, where $\Gamma_{\text{vac}}$ is the cavity-modified vacuum radiation rate and $\bar{n}$ is the equivalent thermal photon number. Additionally, $\gamma_p = \Omega_p^2/\Gamma_2$ and $\gamma_c = \Omega_c^2/\Gamma_2$ represent the effective decay rates induced by the probe field $\Omega_p$ and the coupling field $\Omega_c$, respectively, and $\Omega_{\rm eff} = \Omega_p\Omega_c/\Gamma_2$ is the two-photon effective Rabi coupling between $|1\rangle$ and $|3\rangle$. Under the weak-probe condition $0 \approx \Omega_p \ll \Omega_c$, both $\gamma_p$ and $\Omega_{\rm eff}$ are higher-order corrections and can be neglected in the leading-order analysis. The eigenvalues of $H_{\rm eff}$ can be explicitly expressed as:
\begin{equation}\label{eq:eigenvalues}
	E_1 = 0, \qquad E_{2,3} = \frac{-i\left( \gamma_c + \Gamma_{3} + \Gamma_{4} \right) \pm \sqrt{4\Omega_L^2 - \left( \gamma_c + \Gamma_{3} - \Gamma_{4} \right)^2}}{4}
\end{equation}

When the microwave Rabi frequency reaches $\Omega_{\mathrm{EP}} = |\gamma_c - \Delta\gamma|/2$, where $\Delta\gamma$ is the difference in the total effective coherence decay rates between the two Rydberg states ($\Delta\gamma \equiv \Gamma_{4} - \Gamma_{3}$), the eigenvalues coalesce, marking a second-order exceptional point (EP). In free space, the cavity-induced dissipation vanishes, and the Rydberg coherence decay difference is negligibly small ($\Delta\gamma \approx 0$), so the EP is strictly pinned at $\Omega_{\mathrm{EP}} = \gamma_c/2$\cite{liang2026exceptional}. In contrast, the cavity-engineered system introduces an additional environment-induced dissipation on the Rydberg states. This provides a dissipation-control degree of freedom, allowing the EP position to be continuously tuned via the parameter $\Delta\gamma$, whose cavity-induced contribution is directly governed by the cavity-modified local density of states.

Near the EP, the system exhibits a fundamentally nonlinear response to external perturbations. In practical scenarios, a weak signal field $\Omega_s$ is applied to the system, making the total driving field $\Omega_L\to\Omega_L+\Omega_s$. Substituting this into the eigenvalue expression, the perturbed eigenvalues become $E'_{\pm}=\left[-i(\gamma_c+\Gamma_3+\Gamma_4)\pm\sqrt{4(\Omega_L+\Omega_s)^2-(\gamma_c+\Gamma_3-\Gamma_4)^2}\right]\Big/4$. When the small signal $\Omega_s$ is applied, the original square-root term at the EP is exactly zero, $4\Omega_L^2-(\gamma_c+ \Gamma_3 -\Gamma_4)^2=0$. Expanding the perturbed square-root expression leaves only the terms $8\Omega_L\Omega_s$ and $4\Omega_s^2$. Under the small-signal condition $\Omega_s\ll\Omega_L$, the $4\Omega_s^2$ term is negligible, leaving only the linear cross term. The eigenvalue splitting is therefore given by
\begin{equation}\label{eq:6}
	\Delta f = \mathrm{Re}(E_+' - E_-') = \sqrt{8\Omega_L\Omega_s} \propto \sqrt{\Omega_s}.
\end{equation}

In our cavity-engineered system, the microwave cavity plays two distinct physical roles. First, the cavity enhances the local microwave field. For the local field inside the cavity, we approximate it as uniform along the cavity axis, with a symmetric distribution peaked at the center\cite{liu2025cavity}. The energy stored in the cavity is $W_{s}=\epsilon_{0}\,a b d_{\text{cav}}|E_{\text{MW}}|^{2}/4$, where $a$, $b$, and $d_{\text{cav}}$ are the length, width, and height of the rectangular cavity, $E_{\text{MW}}$ is the intracavity field strength, and $\epsilon_{0}$ is the vacuum permittivity. In the steady state, the stored energy is related to the input power by $W_{s}=P_{\text{in}}Q/\omega_{0}$, where $P_{\text{in}}$ is the input microwave power, $Q$ is the quality factor, and $\omega_{0}=2\pi f_{0}$ is the resonance angular frequency. With this relation, the field at the atoms becomes $E_{\text{cav}}^{2}=4(1-|s_{11}|^{2}-|s_{21}|^{2})Q\,P_{\text{in}}/(\epsilon_{0}\,a b d_{\text{cav}}\,\omega_{0})$, where $s_{11}$ and $s_{21}$ are the reflection and transmission coefficients of the cavity. For comparison, the free-space field produced by the conventional horn antenna at the same position is $E_{\text{free}}^{2}=P_{\text{in}}\,\eta\,g\,\alpha_{1}/(4\pi d_{\text{ant}}^{2})$, where $d_{\text{ant}}$ is the antenna-to-atom distance, $\eta$ is the free-space wave impedance, $g$ is the antenna gain, and $\alpha_{1}$ is the polarization and impedance-matching correction factor. Taking the ratio of the two fields, $E_{\text{cav}}/E_{\text{free}}=\sqrt{FQ}$, where
\begin{equation}\label{eq:F_factor}
	F=\frac{4(1-|s_{11}|^{2}-|s_{21}|^{2})}{\epsilon_{0}\,a b d_{\text{cav}}}\cdot\frac{4\pi d_{\text{ant}}^{2}}{\eta g\alpha_{1}}
\end{equation}
Since the local field satisfies $E_{\text{cav}}=\sqrt{FQ}\,E_{\text{free}}$, the external driving power required to reach a given Rabi frequency $\Omega_{L}$ is reduced to $P_{\text{cav}}=P_{\text{free}}/(FQ)$. This field enhancement directly lowers the microwave power needed to achieve a given atomic response.Second, the cavity induces an additional environmental dissipation on the Rydberg states, which modifies \(\Delta\gamma \) and, according to \(\Omega_{\text{EP}} = \frac{1}{2}|\gamma_c - \Delta\gamma|\), shifts the EP to a lower local Rabi frequency. Combining these two effects, the cavity-engineered system can exploit the enhanced transduction near the EP at much lower microwave driving powers, while avoiding the technical noise and power broadening associated with high-power microwave excitation. To verify this, Fig.~\ref{fig:1}(b) shows the calculated peak splitting versus \(\Omega_L\). In the free-space case (blue line), the EP lies at \(\Omega_{\rm EP}=\gamma_c/2\), with an EIT-AT splitting threshold of about 2.8~MHz. With the cavity (red line), the EP threshold is reduced to about 2.0~MHz, reflecting the cavity-induced modification of the coherence decay difference \(\Delta\gamma\). The EP also marks the boundary of the parity-time (\(\mathcal{PT}\)) symmetry transition, and tuning the EP position directly shifts the \(\mathcal{PT}\) phase boundary.

\begin{figure}[t]
	\centering
	\includegraphics[width=\textwidth,height=0.45\textheight]{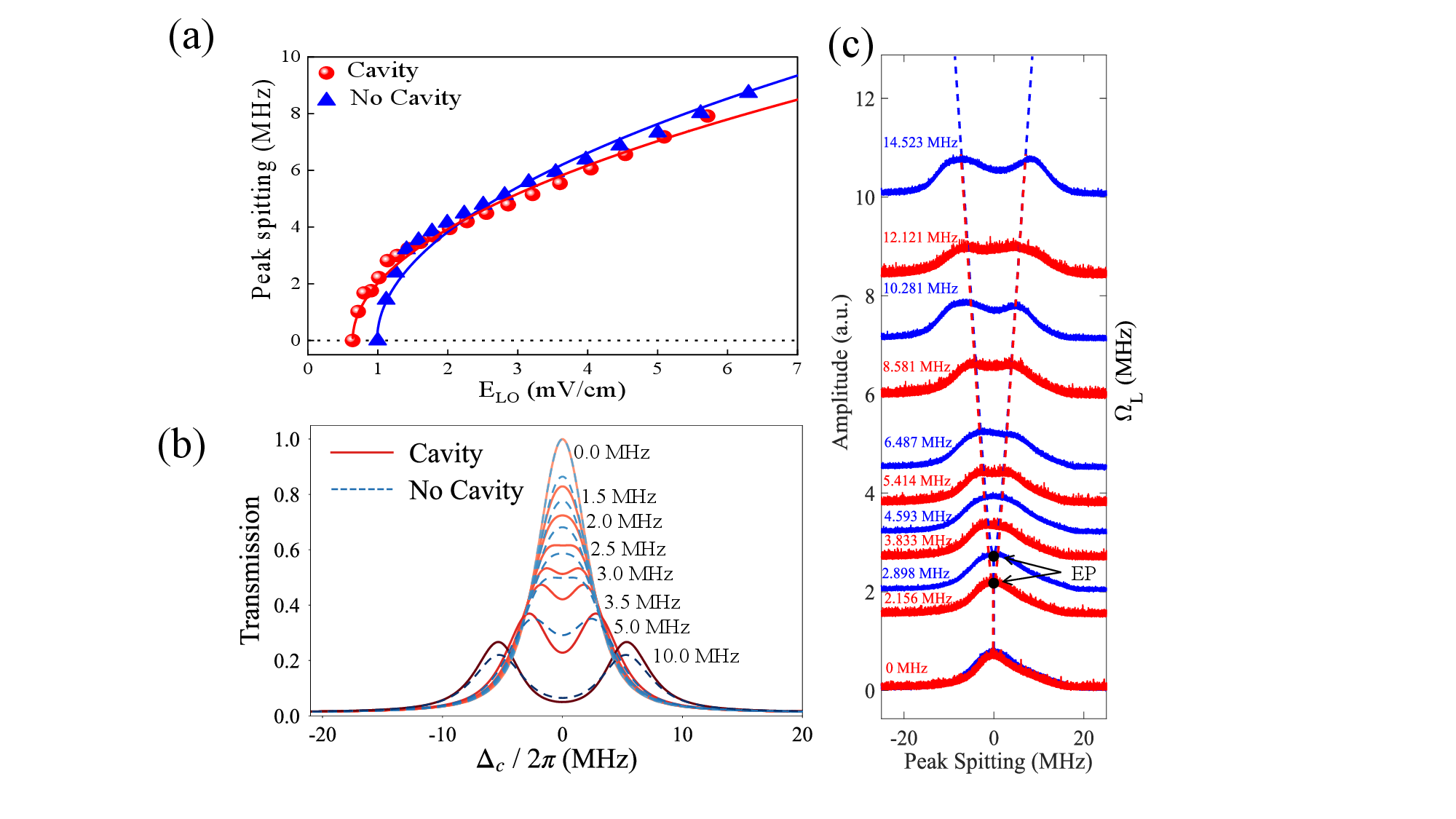}
	\caption{\label{fig:2}Theoretical and experimental comparison of the shifted EP and EIT-AT splitting. (a) Measured peak splitting versus local electric field $E_{\mathrm{LO}}$ for the system with cavity (red dots) and the system without cavity (blue triangles). (b) Calculated probe transmission spectra versus coupling detuning $\Delta_c$ at various microwave Rabi frequencies. Red solid curves represent the system with cavity, and dashed curves represent the system without cavity. (c) Measured vertically stacked transmission spectra illustrating the progressive Autler--Townes splitting with increasing $\Omega_L$ for the system with cavity and the system without cavity.}
\end{figure}

\section{Results and Discussion}
Based on this theoretical model, the experimental schemes are shown in Figs.~\ref{fig:1}(c) and \ref{fig:1}(d). A room-temperature $^{133}\mathrm{Cs}$ cell is used, with states $|1\rangle$--$|4\rangle$ corresponding to $|6S_{1/2},F=3\rangle$, $|6P_{3/2},F=4\rangle$, $|57D_{5/2}\rangle$, and $|58P_{3/2}\rangle$. Counter-propagating 852~nm probe and 509~nm coupling lasers excite the atoms, with beam diameters of 2~mm for both lasers. The glass cell has a length of 100~cm and a radius of 15~cm. The cavity-enhanced system places the cell inside a microwave cavity, whereas the conventional vapor-cell system uses a horn antenna. This structural difference introduces an extra dissipation difference $\Delta\gamma$, competing with the laser-induced dissipation $\gamma_c/2$.

Fig.~\ref{fig:2}(a) shows the measured peak splitting versus $E_{\mathrm{LO}}$. Because the cavity-induced dissipation lowers the threshold, the EP of the cavity-enhanced system (red dots) shifts significantly to a lower field compared to the conventional vapor-cell system (blue triangles). To reveal the underlying spectral evolution, Fig.~\ref{fig:2}(b) presents the theoretical simulation of the probe transmission spectra versus the coupling detuning $\Delta_c$ at various microwave Rabi frequencies. In this theoretical simulation, the red solid and dashed curves represent the cavity-enhanced and conventional vapor-cell systems, and the color gradient indicates the magnitude of $\Omega_L$. Fig.~\ref{fig:2}(c) presents the corresponding vertically stacked measured spectra for both systems. As the microwave power increases, the driving field dresses the Rydberg states, and the resonance peaks undergo a nonlinear splitting near the shifted EP, breaking the conventional linear Autler--Townes scaling. These observations experimentally confirm that the cavity fundamentally lowers the EP threshold and brings the nonlinear splitting regime into a weaker local-field range.

\begin{figure}[t]
	\raggedleft
	\includegraphics[width=\textwidth]{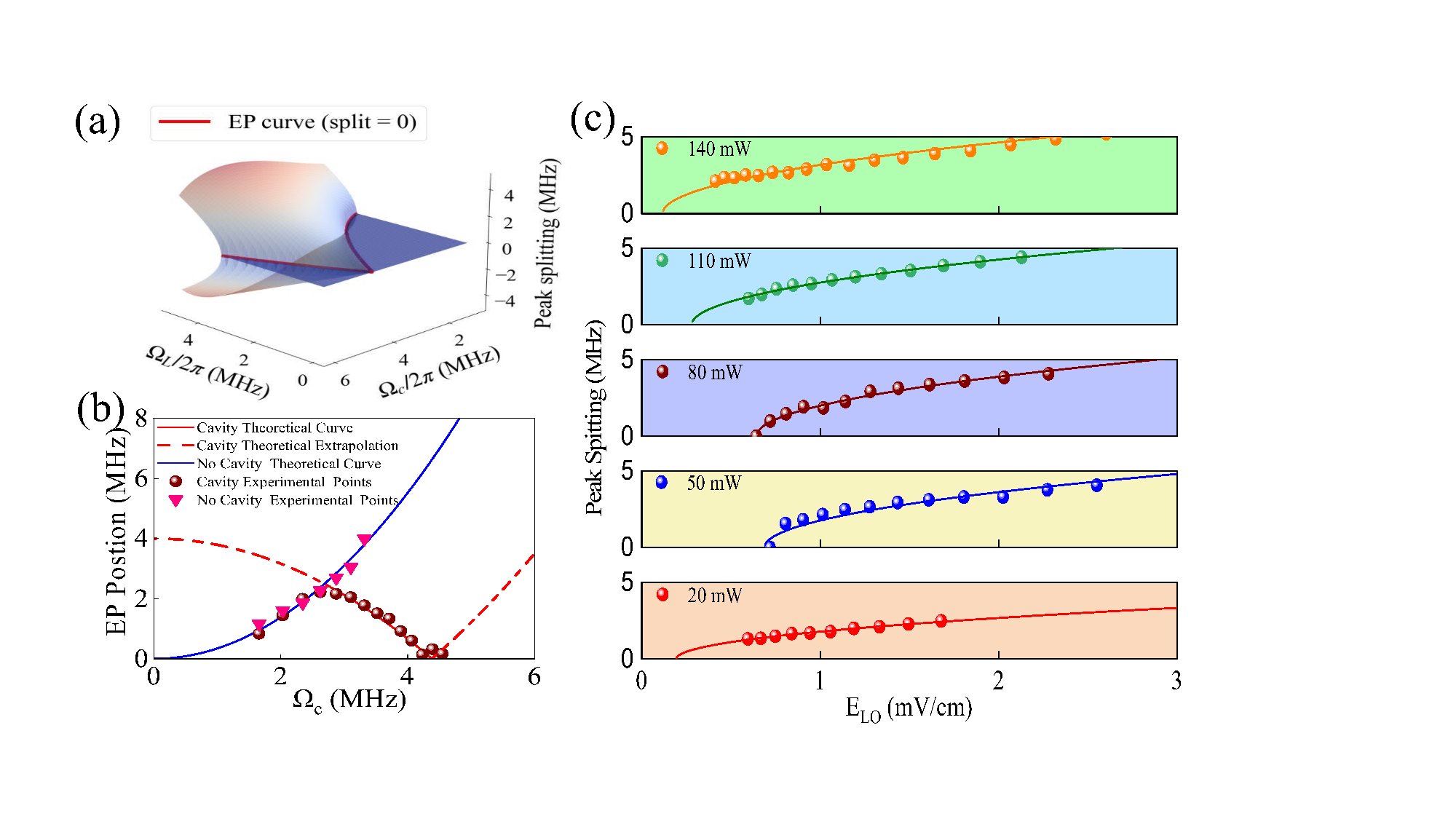}
	\caption{\label{fig:3}Tunability of the exceptional point and the distinct behaviors of the systems with and without cavity driven by the coupling laser power. (a) Three-dimensional theoretical surface of the peak splitting for the system with cavity. The red solid line marks the EP trajectory, exhibiting a significant non-monotonic dependence on $\Omega_c$. (b) EP position versus the coupling Rabi frequency $\Omega_c$. The red solid line and brown dots represent the theoretical curve and experimental data at different coupling laser powers for the system with cavity, while the blue solid line and pink triangles correspond to the system without cavity. (c) Peak splitting versus the local oscillator electric field $E_{LO}$ at several coupling laser powers for the system with cavity. The spheres denote the measured half-branch splitting values at various $E_{LO}$ for different coupling laser powers, and the solid curves are the corresponding theoretical fits.}
\end{figure}

To further investigate the EP tunability, we measure the peak splitting versus the microwave field strength $\Omega_L$ and the coupling laser Rabi frequency $\Omega_c$. Fig.~\ref{fig:3}(a) shows the theoretical peak splitting surface for the cavity-enhanced system, where the red solid line reveals a non-monotonic EP trajectory due to the competition between the environment-induced dissipation difference $\Delta\gamma$ and the coupling-laser decay $\gamma_c/2$. Fig.~\ref{fig:3}(b) compares the experimentally extracted EP positions with theory. The red and blue solid lines represent the theoretical curves for the cavity-enhanced and conventional vapor-cell systems, respectively. While the EP of the conventional vapor-cell system monotonically increases with $\Omega_c$, the cavity-enhanced system exhibits the predicted non-monotonic trend. The brown and pink dots represent the experimental EP positions extracted for the two systems at various coupling laser powers, respectively.

For the cavity-enhanced system, the experimental points deviate from the theoretical curve at low and high coupling powers for different reasons. At low powers, the coupling field is too weak to fully establish the $|3\rangle \leftrightarrow |4\rangle$ coherence, so the cavity-induced dissipation difference $\Delta\gamma$ does not yet act effectively on the slow-coherence dynamics. The system then behaves close to the conventional vapor-cell case, with the EP governed mainly by $\gamma_c$, i.e., $\Omega_{\mathrm{EP}} \approx \gamma_c/2$, which grows with the coupling power. Only when the coupling power is large enough for the two-photon coherence to be well established does $\Delta\gamma$ dominate, and the EP switches to the $|\Delta\gamma-\gamma_c|/2$ dependence and decreases with power.  At high powers, the strong coupling laser induces a pronounced AC Stark shift of state $|3\rangle$, which detunes the microwave transition ($\Delta_L \neq 0$) and distorts the EIT-AT line shape. In addition, power broadening, Doppler broadening, and spatial averaging over the non-uniform beam profile smear out the splitting feature near the EP, driving the spectral fitting toward zero. Only within the optimal intermediate-power regime, where the two-photon coherence is well established and broadening is manageable, do the experiment and theory agree well, confirming that the coupling Rabi frequency is a reliable tuning knob. Finally, Fig.~\ref{fig:3}(c) shows the measured splitting versus $E_{LO}$ at these different coupling laser powers, from which the data in Fig.~\ref{fig:3}(b) are extracted.

\begin{figure}[t]
	\centering
	\includegraphics[width=\textwidth]{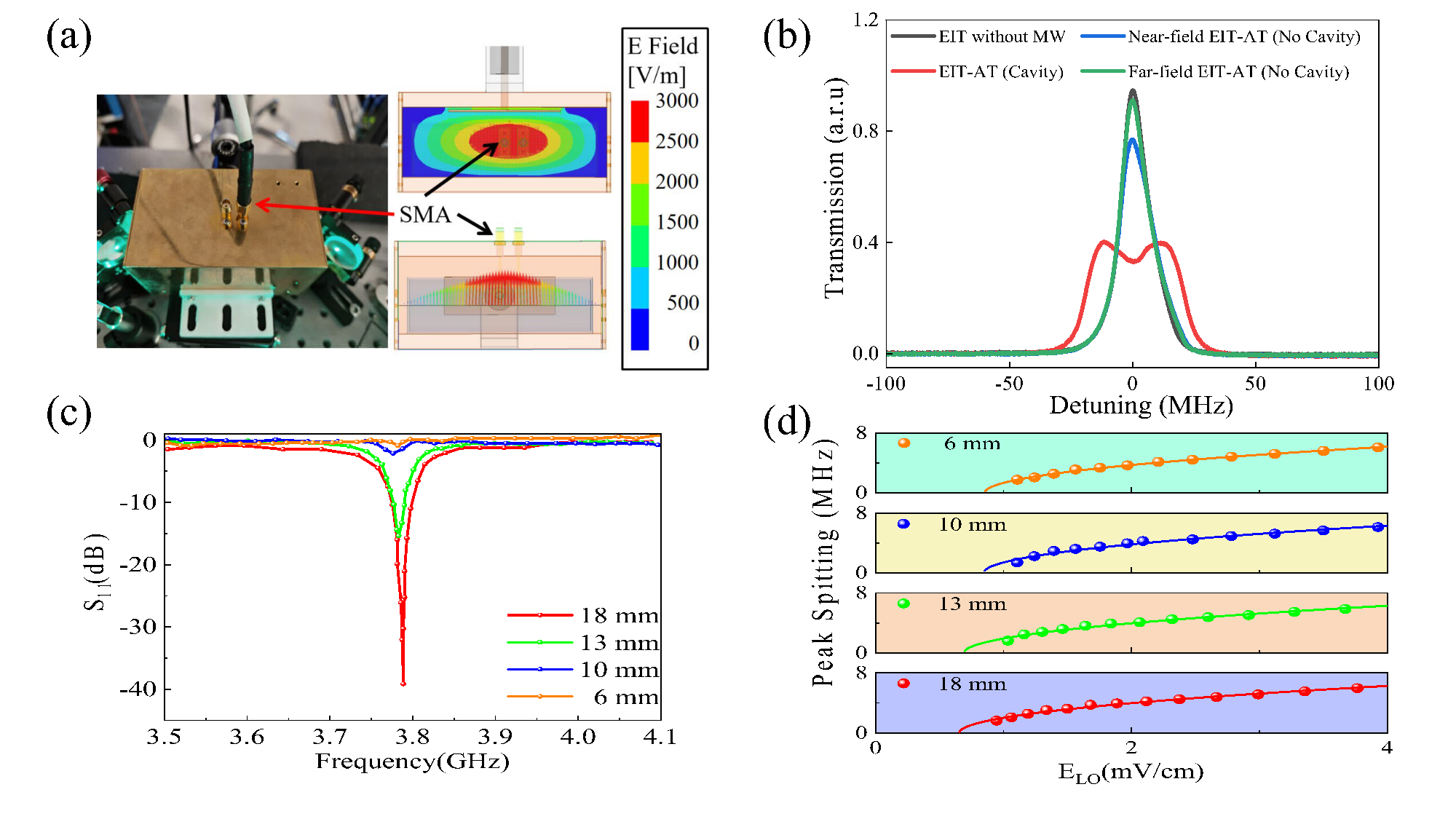}
	\caption{\label{fig:4} Cavity-enhanced control of the exceptional point. (a) Photograph of the microwave cavity and the HFSS-simulated electric field distribution, showing the field magnitude and vector patterns. (b) Under identical probe and coupling laser powers, the measured EIT spectrum without microwave drive (black) and the EIT-AT spectra at the same microwave input power for the cavity (red), the near-field antenna (blue), and the far-field antenna (green). (c) Measured reflection spectra ($S_{11}$) for different SMA probe lengths, which characterize the change in the cavity boundary conditions and total loss. (d) Experimentally extracted peak splitting versus electric field strength for different probe lengths, demonstrating the tuning of the EP.}
\end{figure}
Fig.~4(a) presents a photograph of the microwave cavity and the HFSS-simulated electric field distribution; the field amplitude and vector patterns show that the cavity concentrates the field at the cell position, indicating that the cavity both concentrates and enhances the microwave electric field. To compare the enhancement provided by the cavity with that of a conventional vapor cell, we measured the EIT and EIT-AT spectra for free-space and cavity detection. We first present the EIT spectrum without microwave drive. To eliminate the field loss associated with the far-field distance, we additionally performed a near-field measurement, in which the horn antenna was placed 4~cm from the cell with a gain of 10~dB. Fig.~4(b) compares this EIT spectrum with the EIT-AT spectra measured at the same microwave input power for the cavity, near-field, and far-field configurations. Both the far-field and near-field spectra remain close to the unsplit EIT peak, whereas the cavity spectrum develops a clear splitting under the same microwave drive. This indicates that the cavity enhances the local microwave electric field experienced by the atoms.

In addition, the insertion length of the SMA (SubMiniature version A) coaxial probe, which is inserted into the cavity wall to feed the microwave field, provides a further means to tune the EP. As shown in Fig.~4(c), shortening the probe weakens the $S_{11}$ reflection and broadens the reflection linewidth, indicating increased cavity loss and a lower $Q$. Fig.~4(d) shows that the EP moves toward zero as the probe is lengthened. A longer probe raises the cavity $Q$ and the local density of states, which increases $\Gamma_{\text{vac}}$ and hence $\Delta\gamma=(\gamma_{4}-\gamma_{3})+\Gamma_{\text{vac}}$. On the branch $\Delta\gamma<\gamma_{c}$, the larger $\Delta\gamma$ reduces the mismatch $|\gamma_{c}-\Delta\gamma|$, so that $\Omega_{\text{EP}}=|\gamma_{c}-\Delta\gamma|/2$ decreases and the EP moves toward zero. Conversely, a shorter probe gives a lower $Q$ and a smaller $\Delta\gamma$, so the EP moves away from zero. These results establish the probe length as a continuous and practical EP tuning parameter that acts through the cavity-modified local density of states, providing a control dimension absent in free-space systems.

\begin{figure}[t]
	\includegraphics[width=\textwidth]{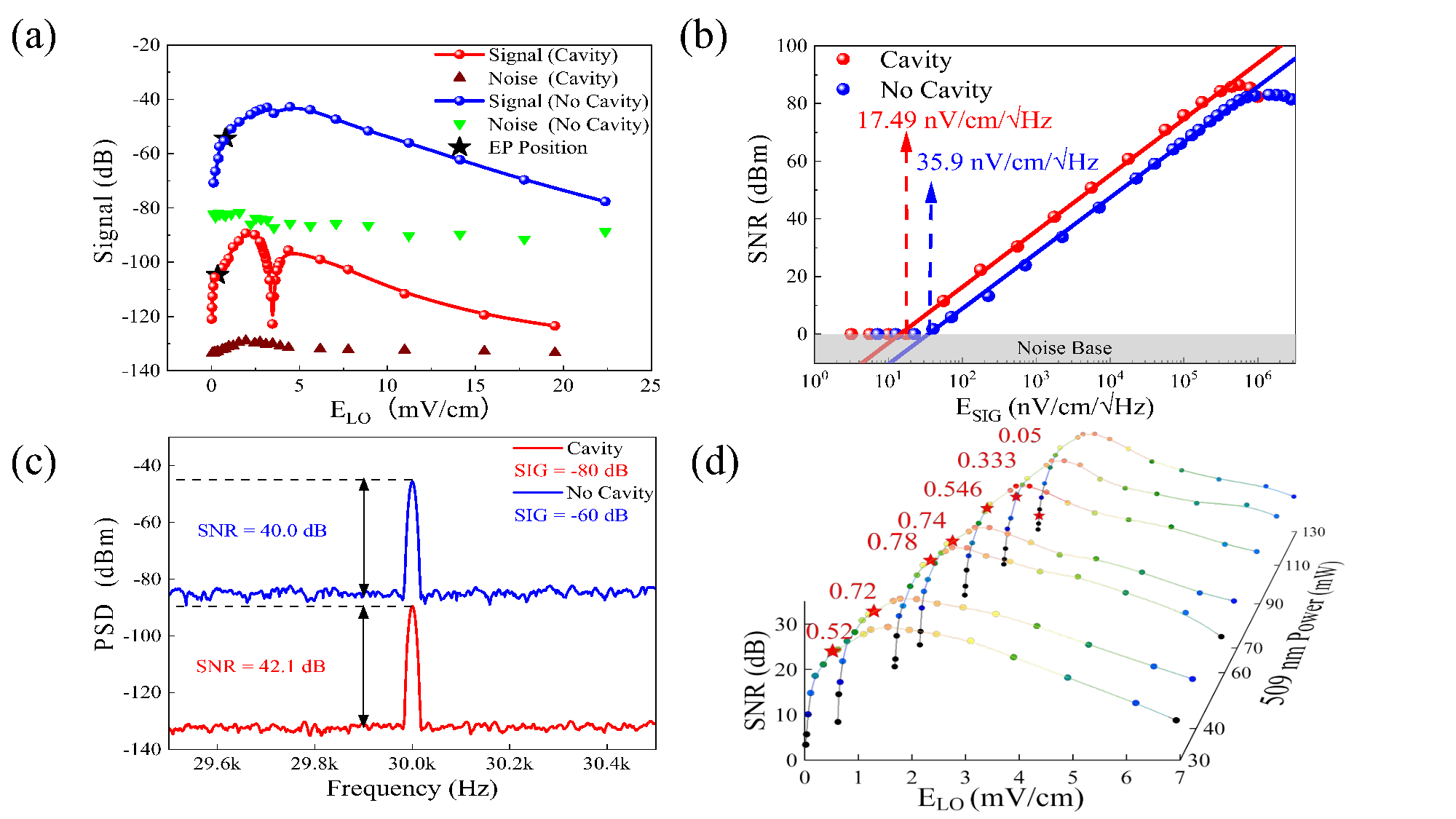}
	\caption{\label{fig:5} Electric field sensitivity of the cavity and free-space reference systems. (a) Signal and noise versus local oscillator field \(E_{\mathrm{LO}}\). The red and blue curves denote the cavity-engineered and free-space systems, respectively, while black stars mark the EP positions. (b) Signal-to-noise ratio (SNR) versus the signal field \(E_{\mathrm{SIG}}\). The dashed lines indicate the extracted sensitivities of \(17.49\ \mathrm{nV/cm/\sqrt{Hz}}\) for the cavity system and \(35.9\ \mathrm{nV/cm/\sqrt{Hz}}\) for the free space. (c) Power spectral density (PSD) with a 10 Hz resolution bandwidth, yielding SNRs of \(42.1\ \mathrm{dB}\) and \(40.0\ \mathrm{dB}\) for the red and blue curves, respectively. (d) SNR versus \(E_{\mathrm{LO}}\) for varying 509 nm coupling laser powers, where the red stars indicate the EP positions.}
\end{figure}

The electric field sensitivity is determined from the measured signal-to-noise ratio (SNR). The minimum detectable electric field is given by
\begin{equation}\label{eq_7} 
	E_{\mathrm{sen}} = \sqrt{10^{(P_{\mathrm{SIG}} - L_{\mathrm{line}} - \mathrm{SNR} - \mathrm{RBW})/10}} \times \beta, 
\end{equation}
where $\beta$ is the calibration coefficient relating the electric field to the input power. From the linear fits, we obtain $\beta_{\mathrm{cav}} = 177.0~\mathrm{mV/cm/\sqrt{mW}}$ for the cavity-enhanced system and $\beta_{\mathrm{conv}} = 22.2~\mathrm{mV/cm/\sqrt{mW}}$ for the conventional vapor-cell system, indicating strong resonant field enhancement inside the cavity. The ratio $\beta_{\mathrm{cav}}/\beta_{\mathrm{conv}} \approx 8$ corresponds to a field enhancement of about 8 and a power enhancement of about 64 at the same input power. Fig.~\ref{fig:5}(a) shows the measured signal and noise versus $E_{\mathrm{LO}}$. The cavity shifts the EP to a lower $E_{\mathrm{LO}}$, significantly suppresses the noise floor, and moves the maximum signal response toward the lower $E_{\mathrm{LO}}$ regime. Notably, a distinct dip appears on the right side of the signal maximum. This originates from the derivative nature of heterodyne detection ($P_{\mathrm{out}} \propto |\partial \alpha / \partial \Omega_{\mathrm{RF}}|^2$)\cite{zhang2026observationcontrolpolaritonnoise}. As the Autler--Townes (AT) splitting exceeds the EIT linewidth, the central absorption enters a plateau, causing the derivative to drop into a valley, followed by a second broad peak as the AT peaks sweep over the EIT edges. Importantly, the EP position (marked by stars) sits at a lower position than the maximum of the signal, indicating that operating exactly at the EP is not the optimal condition for signal response\cite{liang2026exceptional}.

Benefiting from the shifted EP and resonant field enhancement, the optimal sensitivity reaches $17.49~\mathrm{nV/cm/\sqrt{Hz}}$, as shown in Fig.~\ref{fig:5}(b), significantly outperforming the $35.9~\mathrm{nV/cm/\sqrt{Hz}}$ of the conventional vapor-cell system. Fig.~\ref{fig:5}(c) shows the power spectral density at a resolution bandwidth (RBW) of 10~Hz, where the cavity-enhanced system yields an SNR of $42.1$~dB at an input signal power of $-80$~dBm, while the conventional vapor-cell system reaches $40.0$~dB at $-60$~dBm. The cavity-enhanced system therefore maintains a higher SNR at a lower signal power.

Fig.~\ref{fig:5}(d) presents the SNR versus $E_{\mathrm{LO}}$ for different coupling laser powers. As the coupling power increases, the EP position shifts non-monotonically, consistent with Fig.~\ref{fig:3}(b), while the peak SNR always appears within a similar fixed horizontal range and reaches its maximum amplitude at 90 mW. We find experimentally that the maximum SNR is not located exactly at the EP. As established in conventional free-space non-Hermitian systems, operating exactly at the EP induces an eigenbasis collapse\cite{liang2026exceptional}, which amplifies excess fundamental noise that drowns out the signal gain, forcing the optimal working point to remain in the surrounding nonlinear regime. Because this optimal detection window is essentially fixed by the heterodyne setup, tuning the coupling power effectively changes the relative distance between the moving EP and this fixed window. At 90 mW, the EP is tuned to a position that places the fixed window into an ideal nonlinear regime, close enough to benefit from the nonlinear enhancement, yet far enough to avoid the noise explosion. This yields the highest SNR, demonstrating that actively tuning the EP position provides an effective route to optimize the SNR for weak-field detection.
\section{Conclusion}
In summary, we have demonstrated EP-enhanced Rydberg atomic sensing with a microwave cavity, achieving high sensitivity and flexible tunability. By coupling the atomic ensemble to a resonant microwave cavity, the cavity modifies the local electromagnetic density of states and introduces a controllable dissipation difference $\Delta\gamma$ into the effective Hamiltonian, which shifts the EP from $\gamma_c/2$ to $\left|\gamma_c-\Delta\gamma\right|/2$. The EP can be moved by adjusting either the coupling laser power or the probe length, which provides an additional degree of freedom for optimizing the detection conditions. Near the EP, the AT splitting scales as the square root of the signal-field amplitude, so the splitting response per unit field change exceeds that in the linear regime. In addition, the cavity enhances the local electric field by about 8 times, reducing the input power required to reach a given Rabi frequency by about 64 times (18~dB) and thereby lowering the detectable signal-power limit. Experimentally, the optimized cavity-enhanced system achieves a sensitivity of $17.49~\mathrm{nV/cm/\sqrt{Hz}}$, outperforming the conventional vapor-cell system with a horn antenna measured under identical conditions. Importantly, the EP position can be actively tuned through the coupling laser power and the probe length. Using this tunability, we identify an optimal EP working regime that maximizes the SNR for weak-field detection. Because the cavity provides both field enhancement and dissipation control, this platform offers a general route to engineer the non-Hermitian response of Rydberg systems, and it can be extended to other cavity geometries and Rydberg transitions for low-power weak-field sensing.

Further details on the theoretical derivation and the electric-field calibration are provided in the Supplemental Material.
\section{Acknowledgments}
This work was supported by the National Key Research and Development Program of China (Grant No.~2024YFB3909500) and the National Natural Science Foundation of China (Grant Nos.~U2341211, 62501568).The authors thank Shuang Liu for assistance with Fig.~\ref{fig:1}(c)(d) preparation.

%% Bibliography compiled from refs.bib with the APS style file.
\bibliography{reference}

\section*{Supplemental Material}
This supplemental material provides additional details on the theoretical derivations and the electric-field calibration referenced in the main text.
% ==================== Section 1: 理论推导 ====================
\subsection*{ Detailed derivation of the effective non-Hermitian Hamiltonian}

The total Hamiltonian of the system, setting $\hbar=1$:
\begin{subequations}\label{eqs_1}
	\begin{align}
		&H = H_{\text{atom}} + H_{\text{int}}  \\
		&H_{\text{atom}} = \omega_1 |1\rangle\langle 1| + \omega_2 |2\rangle\langle 2| + \omega_3 |3\rangle\langle 3| + \omega_4 |4\rangle\langle 4|\\
		&H_{\text{int}} = 
		\frac{\Omega_p}{2} \left( e^{-i\omega_p t} |2\rangle\langle 1| + e^{i\omega_p t} |1\rangle\langle 2| \right)  + \frac{\Omega_c}{2} \left( e^{-i\omega_c t} |3\rangle\langle 2| + e^{i\omega_c t} |2\rangle\langle 3| \right) \notag\\
		& + \frac{\Omega_L}{2} \left( e^{-i\omega_L t} |4\rangle\langle 3| + e^{i\omega_L t} |3\rangle\langle 4| \right) 
	\end{align}
\end{subequations}
where $H_{\text{atom}}$ is the free Hamiltonian of the atoms, $H_{\text{int}}$ is the interaction Hamiltonian between atoms, $H_{\text{cavity}}$ is the free Hamiltonian of the microwave photons in the cavity, $H_{\text{int-cavity}}$ is the interaction Hamiltonian between the cavity and the atoms, and $H_{\text{drive}}$ is the driving term of the microwave cavity. $\Omega_{p(c,L)} = \sqrt{2\mu_{p(c,L)} E_{p(c,L)}} / \hbar$ is the coupling strength of each energy level, $\mu_{p(c,L)}$ is the transition matrix element between the corresponding levels, $E_{p(c,L)}$ is the effective value of the electric field strength of each light field. 

We apply the unitary transformation,
\begin{equation}\label{eqs_2}
	\begin{aligned}
		U = \exp\biggl\{ -i \biggl[ &\omega_1 |1\rangle\langle 1| + (\omega_1 + \omega_p) |2\rangle\langle 2| + (\omega_1 + \omega_p + \omega_c) |3\rangle\langle 3| \\
		&+ (\omega_1 + \omega_p + \omega_c + \omega_L) |4\rangle\langle 4|  \biggr\},
	\end{aligned}
\end{equation}
to obtain the new Hamiltonian in the rotating frame:
\begin{align}\label{eqs_3}
	H_0 &= U^\dagger H U - i U^\dagger \frac{\partial}{\partial t} U \notag \\
	&= -\Delta_p |2\rangle\langle 2| - (\Delta_p + \Delta_c) |3\rangle\langle 3| - (\Delta_p + \Delta_c + \Delta_L) |4\rangle\langle 4|  \notag \\
	&\quad + \frac{\Omega_p}{2} \bigl( |2\rangle\langle 1| + |1\rangle\langle 2| \bigr)
	+ \frac{\Omega_c}{2} \bigl( |3\rangle\langle 2| + |2\rangle\langle 3| \bigr) \notag\\
	&\quad +\frac{\Omega_L}{2} \left( |4\rangle\langle 3| + |3\rangle\langle 4| \right)
\end{align}
where $\Delta_p = \omega_p - (\omega_2 - \omega_1)$, $\Delta_c = \omega_c - (\omega_3 - \omega_2)$, $\Delta_L = \omega_L - (\omega_4 - \omega_3)$. We set the above detunings $\Delta_p = \Delta_c = \Delta_L = 0$, and the Hamiltonian of the above system can be written in matrix form:
\begin{equation}\label{eqs_9}
	H_2 = \frac{1}{2}
	\begin{pmatrix}
		0 & \Omega_p & 0 & 0 \\
		\Omega_p & 0 & \Omega_c & 0 \\
		0 & \Omega_c & 0 & \Omega_L  \\
		0 & 0 & \Omega_L  & 0
	\end{pmatrix}.
\end{equation}

The dissipation in our four-level system originates from three distinct physical processes, described by the Lindblad master equation
\begin{equation}\label{eqs:master}
	\dot{\rho}=-\frac{i}{\hbar}[H_0,\rho]+\mathcal{L}_{\text{pop}}(\rho)+\mathcal{L}_{\text{env}}(\rho),
\end{equation}
where each superoperator acts on the density matrix as $\mathcal{L}_{\alpha}(\rho)=\sum_{m\in\alpha}\left(L_m\rho L_m^\dagger-\frac{1}{2}\{L_m^\dagger L_m,\rho\}\right)$, with $L_m$ the jump operators and $\{a,b\}=ab+ba$ the anticommutator. $\mathcal{L}_{\text{pop}}$ is the superoperator for the atomic population decay of the intermediate state $|2\rangle$ and the Rydberg states $|3\rangle,|4\rangle$,
\begin{equation}
	\mathcal{L}_{\text{pop}}(\rho)=\sum_{j=2,3,4}\gamma_j\left(L_j\rho L_j^\dagger-\frac{1}{2}\{L_j^\dagger L_j,\rho\}\right),
	\qquad L_2=|1\rangle\langle 2|,\quad L_3=|2\rangle\langle 3|,\quad L_4=|3\rangle\langle 4|,
\end{equation}
where $\gamma_j$ are the population decay rates. $\mathcal{L}_{\text{env}}$ is the superoperator for the environment-induced transitions between the two Rydberg states,
\begin{equation}
	\mathcal{L}_{\text{env}}(\rho)=\Gamma_{43}\left(L_{43}\rho L_{43}^\dagger-\frac{1}{2}\{L_{43}^\dagger L_{43},\rho\}\right)+\Gamma_{34}\left(L_{34}\rho L_{34}^\dagger-\frac{1}{2}\{L_{34}^\dagger L_{34},\rho\}\right),
\end{equation}
with $L_{43}=|3\rangle\langle4|$ and $L_{34}=|4\rangle\langle3|$.

We now derive $\Gamma_{43}$ and $\Gamma_{34}$ from the thermal-bath master equation. For the two-level subspace $\{|3\rangle,|4\rangle\}$ coupled to a bath, $H=H_S+H_B+H_I$ with $H_S=\frac{\hbar\omega_{43}}{2}\sigma_z$, $H_B=\sum_k\hbar\omega_k b_k^\dagger b_k$, and $H_I=\hbar\sum_k\left(g_k\sigma_+b_k+g_k^*\sigma_-b_k^\dagger\right)$, where $\sigma_+=|4\rangle\langle3|$ and $\sigma_-=|3\rangle\langle4|$. In the interaction picture,
\begin{equation}
	\tilde H_I(t)=\hbar\sum_k\left(g_k\sigma_+b_k e^{i\Delta_k t}+g_k^*\sigma_-b_k^\dagger e^{-i\Delta_k t}\right),
	\qquad \Delta_k=\omega_{43}-\omega_k.
\end{equation}
Integrating the von Neumann equation once and substituting back gives the exact second-order equation
\begin{equation}
	\frac{d\tilde\rho_{\text{tot}}}{dt}=-\frac{i}{\hbar}[\tilde H_I(t),\tilde\rho_{\text{tot}}(0)]-\frac{1}{\hbar^2}\int_0^t dt'\,[\tilde H_I(t),[\tilde H_I(t'),\tilde\rho_{\text{tot}}(t')]].
\end{equation}
Tracing over the bath with a separable initial state and applying the Born approximation $\tilde\rho_{\text{tot}}(t')\approx\tilde\rho_S(t)\otimes\rho_B$, the first term vanishes and
\begin{equation}
	\frac{d\tilde\rho_S}{dt}=-\frac{1}{\hbar^2}\int_0^t dt'\,\mathrm{Tr}_B\left[\tilde H_I(t),[\tilde H_I(t'),\tilde\rho_S(t)\otimes\rho_B]\right].
\end{equation}
Only the thermal correlators $\langle b_kb_{k'}^\dagger\rangle_B=(\bar n_k+1)\delta_{kk'}$ and $\langle b_k^\dagger b_{k'}\rangle_B=\bar n_k\delta_{kk'}$ survive, with $\bar n_k=[e^{\hbar\omega_k/k_BT}-1]^{-1}$. Setting $\tau=t-t'$ and extending the upper limit to infinity (Markov approximation), and using
\begin{equation}
	\int_0^\infty d\tau\,e^{i\Delta_k\tau}=\pi\delta(\Delta_k)+i\mathcal{P}\frac{1}{\Delta_k},
\end{equation}
the real part enforces $\omega_k=\omega_{43}$, so $\bar n_k\to\bar n(\omega_{43})\equiv\bar n$, and
\begin{equation}
	\Gamma_{43}=J(\omega_{43})(\bar n+1),\qquad \Gamma_{34}=J(\omega_{43})\bar n,\qquad J(\omega)=\Gamma_{\text{vac}}.
\end{equation}
The secular approximation then gives the Lindblad form above, with $\Gamma_{43}-\Gamma_{34}=\Gamma_{\text{vac}}$. Under the no-jump evolution, $L_{43}^\dagger L_{43}=|4\rangle\langle4|$ and $L_{34}^\dagger L_{34}=|3\rangle\langle3|$. Having obtained the environment-induced transitions, we now combine all dissipation channels into the no-jump effective Hamiltonian. 
\begin{equation}
	H_{\mathrm{3}}=H_0-\frac{i}{2}\Bigl[
	\gamma_2|2\rangle\langle2|
	+\left(\gamma_3+\Gamma_{34}\right)|3\rangle\langle3|
	+\left(\gamma_4+\Gamma_{43}\right)|4\rangle\langle4|
	\Bigr].
\end{equation}
We define the total coherence decay rates as
\begin{equation}\label{eq:Gammas}
	\Gamma_2=\gamma_2,\qquad
	\Gamma_3=\gamma_3+\Gamma_{34},\qquad
	\Gamma_4=\gamma_4+\Gamma_{43},
\end{equation}
the full Hamiltonian including dissipation is written as:
\begin{equation}\label{eq_10}
	H_4 = \frac{1}{2}
	\begin{pmatrix}
		0 & \Omega_p & 0 & 0 \\
		\Omega_p & - i \Gamma_2 & \Omega_c & 0 \\
		0 & \Omega_c &  - i \Gamma_3 & \Omega_L \\
		0 & 0 & \Omega_L  & -i \Gamma_4 
	\end{pmatrix}.
\end{equation}
We eliminate the intermediate state \(|2\rangle\) under the adiabatic approximation. The Schr\"odinger equation is:
\begin{equation}\label{eq_11}
	i\hbar \frac{\partial}{\partial t} \Psi(\mathbf{r}, t) = \hat{H} \Psi(\mathbf{r}, t)
\end{equation}
Substituting $H_3$ into the Schr\"odinger equation and considering only the probability amplitudes, we obtain:
\begin{subequations}\label{eqs_12}
	\begin{align}
		&i \dot{\Psi}_{(1, n)} = \Omega_p \Psi_{(2, n)}\\
		&i \dot{\Psi}_{(2, n)} = \Omega_p \Psi_{(1, n)} - i \Gamma_2 \Psi_{(2, n)} + \Omega_c \Psi_{(3, n)}\\
		&i \dot{\Psi}_{(3, n)} = \Omega_c \Psi_{(2, n)} - i\Gamma_3 \Psi_{(3, n)} + \Omega_L \Psi_{(4, n)} \\
		&i \dot{\Psi}_{(4, n)} = \Omega_L \Psi_{(3, n)} -i \Gamma_4 \Psi_{(4, n)}
	\end{align}
\end{subequations}
Since $\Gamma_2$ is very large and the probe laser is sufficiently weak such that the excited-state population remains negligible ($\rho_{22}\approx0$), the amplitude $\Psi_{(2,n)}$ evolves much faster than the other system dynamics. We therefore set $\dot{\Psi}_{(2,n)}\approx0$ and solve for $\Psi_{(2,n)}$,
\begin{equation}\label{eqs_13}
	\Psi_{(2,n)}=-\frac{i\Omega_p\Psi_{(1,n)}+i\Omega_c\Psi_{(3,n)}}{\Gamma_2}.
\end{equation}
Substituting this into the equations for $\Psi_{(1,n)}$, $\Psi_{(3,n)}$, and $\Psi_{(4,n)}$, and defining
\begin{equation}
	\gamma_p=\frac{\Omega_p^2}{\Gamma_2},\qquad
	\gamma_c=\frac{\Omega_c^2}{\Gamma_2},\qquad
	\Omega_{\mathrm{eff}}=\frac{\Omega_p\Omega_c}{\Gamma_2},
\end{equation}
we obtain the effective Hamiltonian on $\{|1\rangle,|3\rangle,|4\rangle\}$,
\begin{equation}\label{eqs_14}
	H_{\mathrm{eff}}=\frac{1}{2}
	\begin{pmatrix}
		-i\gamma_p & -i\Omega_{\mathrm{eff}} & 0\\
		-i\Omega_{\mathrm{eff}} & -i\gamma_c-i\Gamma_3 & \Omega_L\\
		0 & \Omega_L & -i\Gamma_4
	\end{pmatrix}.
\end{equation}
Because $0\approx\Omega_p\ll\Omega_c$, both $\gamma_p$ and $\Omega_{\mathrm{eff}}$ are higher-order corrections and can be neglected in the leading-order analysis. The eigenvalues of $H_{\mathrm{eff}}$ are then
\begin{equation}\label{eqs_15}
	E_1=0,\qquad
	E_{2,3}=\frac{-i\left(\gamma_c+\Gamma_3+\Gamma_4\right)\pm\sqrt{4\Omega_L^2-\left(\gamma_c+\Gamma_3-\Gamma_4\right)^2}}{4}.
\end{equation}
The exceptional point is reached when $E_2$ and $E_3$ coalesce, i.e., when the square-root term vanishes,
\begin{equation}\label{eq_16}
	\Omega_L=\Omega_{\mathrm{EP}}\equiv\frac{1}{2}\left|\gamma_c+\Gamma_3-\Gamma_4\right|.
\end{equation}
Defining $\Delta\gamma\equiv\Gamma_4-\Gamma_3$, this becomes
\begin{equation}\label{eq_17}
	\Omega_{\mathrm{EP}}=\frac{1}{2}\left|\gamma_c-\Delta\gamma\right|
	=\left|\frac{\gamma_c}{2}-\frac{\Delta\gamma}{2}\right|.
\end{equation}
When the cavity-induced dissipation is absent, the environment induces no net asymmetry between the two Rydberg states, so $\Delta\gamma\approx0$ and the EP returns to
\begin{equation}\label{eq_18}
	\Omega_{\mathrm{EP}}=\frac{\gamma_c}{2}.
\end{equation}
\subsection*{Electric-field calibration and electric-field sensitivity}

\begin{figure}[t]
	\centering
	\includegraphics[width=0.7\textwidth]{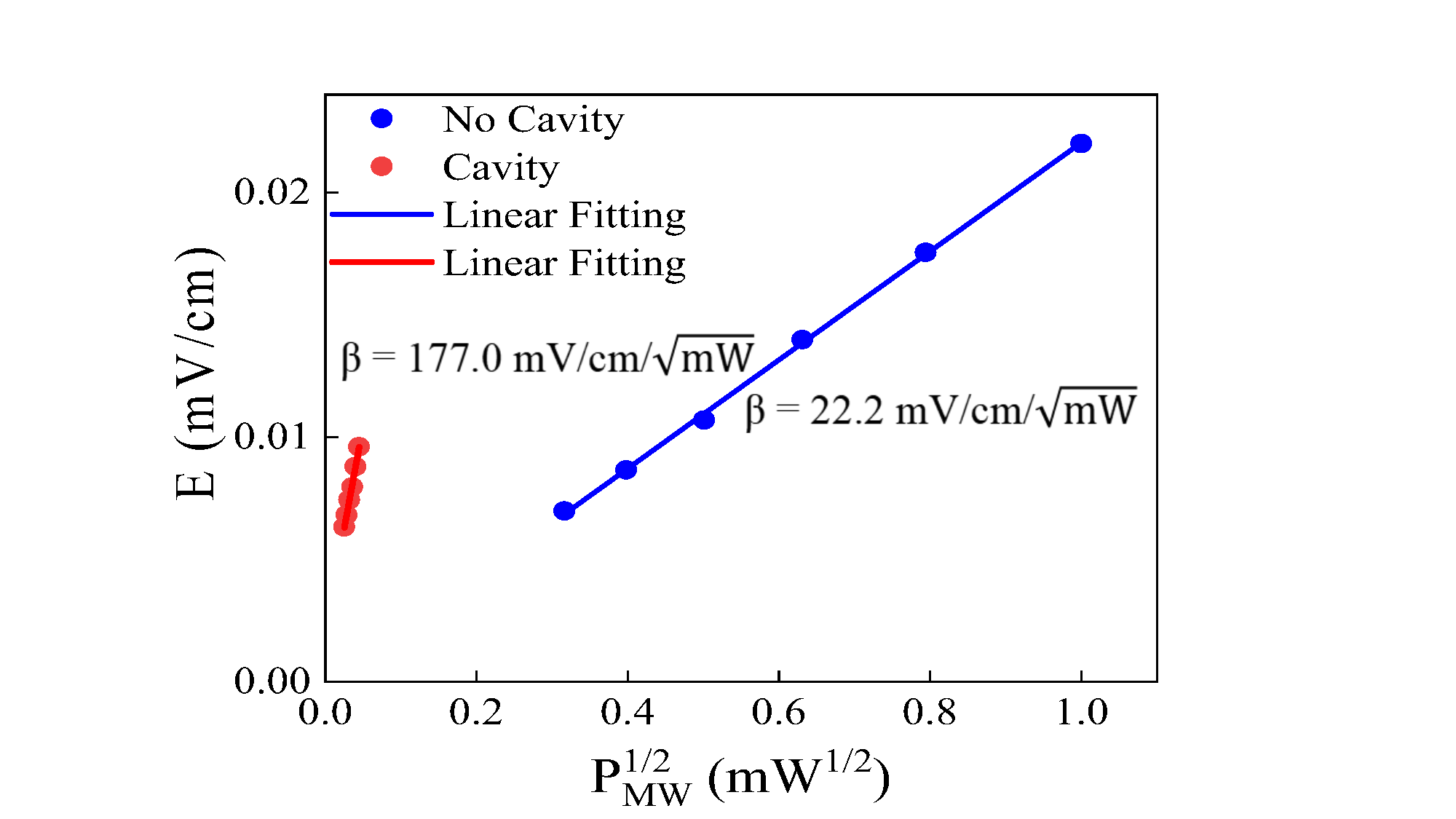}
	\caption{Experimental calibration of the electric field strength $E$ as a function of the square root of the microwave power $P_{\mathrm{MW}}$ for the cavity-engineered system and the conventional vapor cell system. The linear fit yields the calibration coefficient $\beta$.}
	\label{fig:supp3}
\end{figure}

To convert the microwave output power $P_{\mathrm{MW}}$ into the electric field strength $E$ experienced by the atoms, the proportionality between these two quantities must be determined. Under fixed experimental conditions, the electric field strength is approximately proportional to the square root of the microwave power, namely $E = \beta \sqrt{P_{\mathrm{MW}}}$, where $\beta$ is the calibration coefficient to be determined. The calibration is performed in the linear regime far from the exceptional point, where the Autler--Townes splitting depends linearly on the electric field strength. We measured the electric field strength $E$ as a function of $\sqrt{P_{\mathrm{MW}}}$ for both the cavity-engineered system and the conventional antenna system, with the results shown in Fig.~\ref{fig:supp3}. In both configurations, the data exhibit a clear linear correlation. The fitted calibration coefficients are $\beta_{\mathrm{cav}} = 177.0~\mathrm{mV/cm/\sqrt{mW}}$ and $\beta_{\mathrm{CON}} = 22.2~\mathrm{mV/cm/\sqrt{mW}}$. These coefficients are used throughout the experiment to convert the microwave output power into the local field strength at the atomic position under the same experimental conditions.

These coefficients are used throughout the experiment to convert the microwave output power into the local field strength at the atomic position under the same experimental conditions. Following this calibration procedure, we evaluate the minimum detectable electric-field sensitivity. Under the measurement condition, the input signal power delivered to the system is set to \(P_{\mathrm{SIG}} = -80\ \mathrm{dBm}\) with a microwave line loss of \(L_{\mathrm{line}} = 5.8\ \mathrm{dB}\). The electric-field sensitivity \(E_{\mathrm{sen}}\) is determined using the standard definition:
\begin{equation}\label{eq_21}
	E_{\mathrm{sen}} = \sqrt{10^{(P_{\mathrm{SIG}} - L_{\mathrm{line}} - \mathrm{SNR} - \mathrm{RBW})/10}} \times \beta,
\end{equation}
where \(\mathrm{SNR}\) denotes the measured signal-to-noise ratio in dB, and \(\mathrm{RBW}\) is the resolution bandwidth of the spectrum analyzer. From the measurement shown in Fig.~5(c), the SNR is approximately \(42.1\ \mathrm{dB}\) at an \(\mathrm{RBW}\) of \(10\ \mathrm{Hz}\). Substituting these parameters and the calibration coefficient \(\beta_{\mathrm{cav}} = 177.0\ \mathrm{mV/cm/\sqrt{mW}}\) into Eq.~\eqref{eq_21} yields a sensitivity of:
\begin{equation}\label{eq_22}
	E_{\mathrm{sen}} = 17.49\ \mathrm{nV/cm/\sqrt{Hz}}.
\end{equation}

\end{document}